# Multilayer-enabled on-surface photopolymerization of diaza-polyphenylene

Jun Long[1,2], Guangyao Miao[1,3], Yan Wang[1,3], Yichen Jin[3], Jingyun Tan[4], José D. Cojal-Gonzalez[3], Alejandro Perez-Paz[5], Islam S. Marae[4], Duncan Mowbray[6], Xiushang Xu[7], Akimitsu Narita[4], C.-A. Palma[1,2]

[1]Chinese Academy of Sciences, Institute of Physics, 100190 Beijing, P. R. China
[2]University of Chinese Academy of Sciences, 100190 Beijing, P. R. China
[3]Humboldt-Universität zu Berlin, Department of Physics, 12489 Berlin, Germany
[4]Organic and Carbon Nanomaterials Unit, Okinawa Institute of Science and Technology Graduate University, Okinawa, Japan
[5]Departamento de Química, National University of Colombia, 111321 Bogotá, Colombia
[6]Nanostructured Materials Engineering Group, School of Physical Sciences and Nanotechnology, Yachay Tech University, Urcuquí 100119, Ecuador
[7]Marine College, Shandong University, 264209 Weihai, P. R. China

**Abstract**: The use of irradiation to steer reactions at interfaces has long been recognized as one frontier in on-surface synthesis. Thus far, however, in the case of C–C coupling from halogenated precursors for on-surface polymer fabrication, halogen photolysis on metals has not provided advantages over thermally induced dehalogenation. Here we show that photopolymerization enables the formation of diazabenzene chains on Au(111) otherwise inaccessible through thermal annealing. The reaction occurs following the multilayer deposition of the materials, introducing an avenue towards the generalization of on-surface synthesis reactions which appear not to occur without light at interfaces.

## Introduction

On-surface synthesis has come to be recognized as an effective strategy to attain precise nanostructures at solid interfaces[1-4]. Unlike top-down approaches, bottom-up assembly from halogenated precursors allows covalent nanostructures to be built with atomic precision[5, 6]. Solid surfaces, particularly Au(111), provide an ideal template due to their high chemical stability, and compatibility with scanning probe characterization, as their relative chemical inertness allows molecules adsorbed on the surface to undergo self-directed on-surface reactions[7, 8].

Over the past decade, thermal reactions such as Ullmann-type couplings and subsequent cyclodehydrogenation steps have been established as reliable approaches to fabricate graphene nanoribbons and conjugated polymers on Au(111)[9-16]. However, these studies have predominantly focused on pure carbon precursors, whereas the controlled incorporation of nitrogen-containing (N-) precursors into graphenic or polymeric structures remains far less explored. Introducing N-precursors is particularly attractive, as they allow modulation of local electronic states[17-19] and may stabilize reactive intermediates[20]. Still, a central challenge lies in preventing thermal desorption and low coupling selectivity at elevated annealing temperatures while achieving long-range covalent coupling, which may strand reactive intermediates before they can appropriately align, resulting in localized, defective aggregates.

Photoinduced reactions provide an elegant, orthogonal alternative to thermally-induced reactions[21-31]. In the context of polymerization, utilizing tailored light irradiation to selectively trigger the initial bond cleavage, photochemical activation successfully decouples the reaction initiation step from the thermal energy that governs molecular diffusion[27-39]. This critical decoupling is highly advantageous whenever thermal diffusion is not a rate-limiting step, preventing the thermal deterioration of monomeric building blocks[37, 40]. Furthermore, controlled photoexcitation unlocks reaction pathways inaccessible to pure thermal heating—such as enhanced photolytic selectivity[37], photoinitiated chain-growth radical polymerization[41], and hybrid-mechanism chain formation, thereby improving control over the synthesized molecular architecture[33, 42, 43]. The possibility of building molecule-based nanostructures with spatial precision, such as polymers, graphene nanoribbons or their two-dimensional counterparts, would enable the blueprinting of future molecule-based device elements down to the atomic scale. Notwithstanding these advantages, photochemical activation at metallic interfaces remains challenging[21, 24, 27, 31], owing to competing hot-electron[44] or photoelectron-mediated excitation[28] alongside substrate-mediated band excitation[21], charge-transfer and rapid relaxation[45]. Therefore, insulating substrates—such as alkali-halide surfaces[41] and boron nitride layers[36]–have generally been preferred over metallic interfaces.

Here, we show that molecular multilayers of 1,4-bis(4-bromophenyl)piperazine (BBPP) on metallic Au(111) readily undergo dehalogenation and C–C coupling, a reaction that is not accessible thermally. Specifically, as a N-containing precursor on Au(111), BBPP combines bromophenyl substituents enabling surface-assisted dehalogenation and piperazine heterocycle containing $sp^3$-nitrogen atoms that may be dehydrogenated into an antiaromatic diazabenzene. Ultimately, this system allows us not only to fabricate N-containing conjugated nanostructures via a thermally inaccessible pathway, but also to establish molecular multilayers as a viable strategy to overcome substrate-induced adverse effects for on-surface photochemistry on metals (**Scheme 1**).

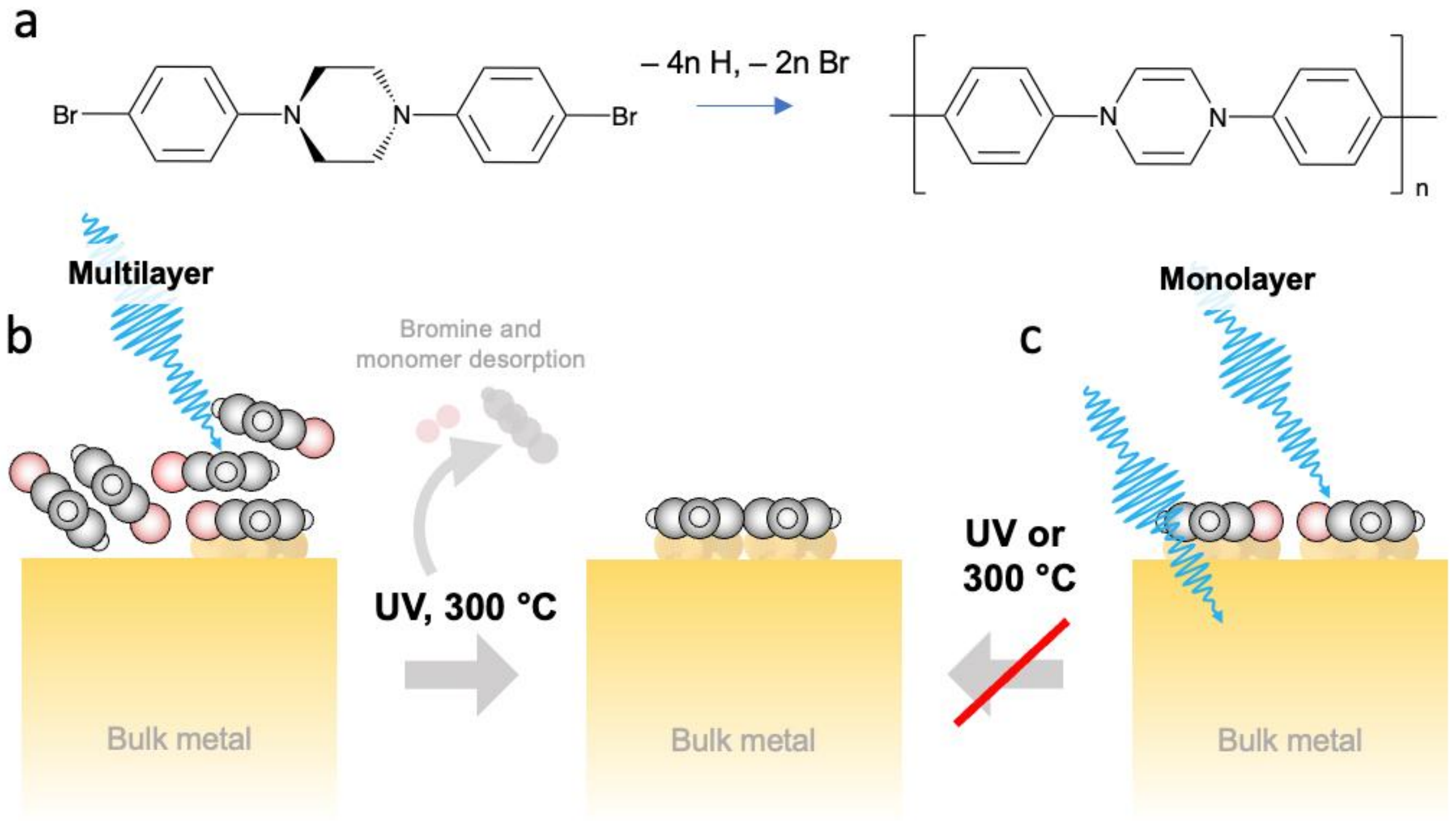

**Scheme 1.** Photoinduced multilayer polymerization on a metal surface. (**a**) Conversion of 1,4-bis(4-bromophenyl)piperazine (BBPP) into diazabenzene chains via loss of 2 Br and 4 H. (**b**) In a multilayer film, UV irradiation activates dehalogenation of upper layers decoupled from the bulk metal, while 300 °C annealing removes bromine and unreacted monomers via desorption, yielding polymer chains (depicted as dimerisation, center). (**c**) In a monolayer directly coupled to the metal, substrate-mediated quenching suppresses photoreaction, and neither UV irradiation nor 300°C annealing produces polymerization (crossed arrow).

## Results

Thermal polymerization of BBPP on Au(111) was first examined by depositing the precursor via molecular beam epitaxy and applying sequential annealing treatments (**Figure 1**). Large-scale STM data reveals a multilayer self-assembled molecular network (**Figure 1a**) obtained following deposition and annealing up to180 °C. Although the assembly exhibits a discernible trimeric ordering tendency, the overall packing is reminescent of a glass-like topography, containing abundant structural non-hexagonal packing defects. Higher-magnification data resolves the trimeric, pinwheel-like junctions, each bearing an off-center bright protrusion along its outer edge (**Figure 1b**). The off-center protrusion (indicated by cyan arrows respectively) corresponds to one of the two axial hydrogens of BBPP in Tersoff–Hamann STM simulations of a DFT-optimized BBPP regular monolayer on Au(111) ($a = b = 31.735\,Å$; **Figure 1c**), suggesting that the pattern following 180 °C annealing consists of unreacted monomers, governed by weakly directional intermolecular interactions, consistent with C–H…Br hydrogen-halogen bonds.

Raising the annealing temperature to 240 °C triggers desorption and disrupts the self-assembled pattern, leaving mostly isolated molecules across the gold terraces (**Figure 1d**).

Each molecule displays finer intramolecular contrast in the constant height data: a spindle-shaped contour with two lateral lobes and a central bowtie-shaped dark depression. The absence of an off-center protrusion, and close agreement with the dehydrogenated single-monomer STM simulation (**Figure 1e**) indicates that the surviving species remain brominated albeit a transformation of the piperazine into a planar, potentially antiaromatic, diazabenzene. It is worth noting that although the individual molecules remain isolated reminescent of electrostatic repulsion, no Kondo effect is found which would indicate an unpaired electron in diazabenzene, corresponding to a transition into a more stable non-aromatic cationic diazabenzene form[19].

Further annealing to 300 °C leads to irregular clusters and occasional dimers, with no extended chains detected (**Figure 1f**). Only a minor fraction partly debrominates and appear to form dimers (circled in **Figure 1f** cf. detail in **Figure S1**). Purely thermal activation therefore fails to promote extended polymerization on Au(111), as desorption outcompetes intermolecular coupling at elevated temperatures. The average lateral dimension of the STM single-molecules at 240 °C and 300 °C are (18.2 ± 0.1) Å. The measured lateral dimension is within 10% of the length obtained from STM simulations, 20 Å, which corresponds to an optimised molecular length of 15.12 Å plus the Tersoff-Hamann contrast assigned to the bromine atoms.

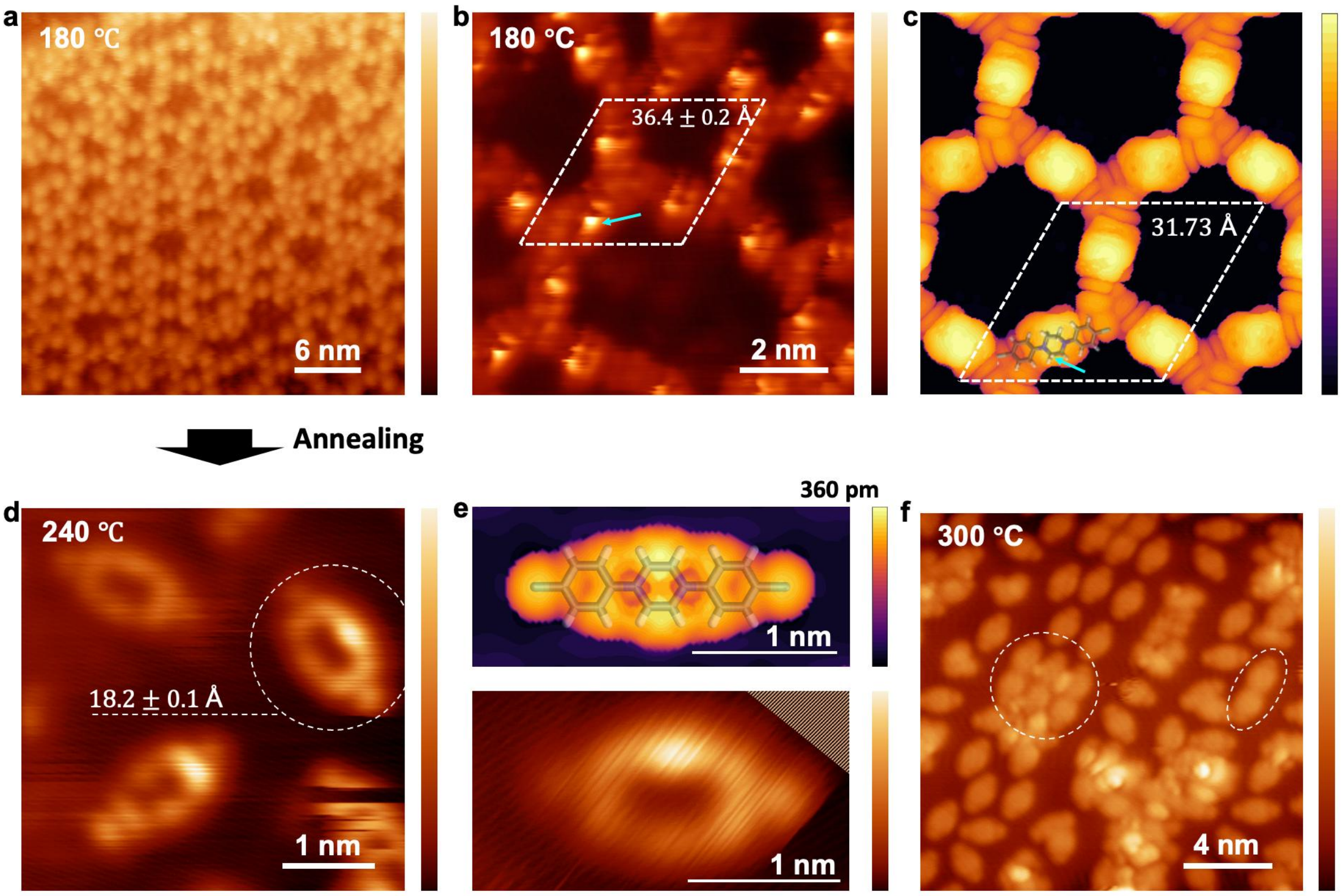

**Figure 1. Attempts at thermal debromination and successful dehydrogenation into diazabenzene.** (**a**) 4 K STM image of self-assembled BBPP multilayer on Au(111) after annealing up to 180 °C for 30 min. (**b**) Close-up STM image of the molecular junctions forming a triangular

pinwheel-like motif in an embedded rhombus of side $31.7 \pm 0.2\,\text{Å}$. including the trimeric unit (**c**) Tersoff–Hamann simulated STM image of a BBPP monolayer on a single-layer Au(111) slab ($V_b = -0.4\,V,\ I_t = 1\,pA$), calculated via LDA-DFT (GPAW, 340 eV cutoff) using a commensurate hexagonal model containing three molecules per unit cell ($a = b = 31.73\,\text{Å},\ \theta = 60°$). The supramolecular pattern was superposed with the molecular structure. (**d**) Constant height STM data of isolated BBPP monomers after 30 min of 240 °C annealing, exhibiting bowtie-shaped dark depressions at the molecular centers. (**e**) Cropped image from circle in (d) of a monomer (lower) and a Tersoff–Hamann simulated STM data (upper) of a dehydrogenated BBPP monomer (1,4-bis(4-bromophenyl)-1,4-dihydropyrazine) on a Au(111) slab ($V_b = -0.4\,V,\ I_t = 1\,pA$), obtained from LDA-DFT calculations (GPAW, 340 eV cutoff). Corresponding molecular structure was overlaid and the distance between the bromine atoms at both ends, after optimization, is 15.12 Å (**f**) STM data after annealing at 300 °C for 30 min, showing dispersed molecules and irregular clusters. The lateral size of a monomer was measured by sampling from the eight circled molecules similar to (d) to 18.2 ± 0.1 Å.

Apart from the transition from the amorphous network to individual monomers in **Figure 1**, it is worth noting that thermal annealing was attempted twice under multilayer deposition conditions, yielding similar results to the data presented in **Figure 1**. In contrast, combining multilayer preparations with UV irradiation with subsequent thermal treatment enables the formation of extended BBPP chains on Au(111) (**Figure 2**). Following multilayer deposition large-scale STM imaging reveals stripe-like domains across the multilayer surface (**Figure 2a**). Subsequent UV irradiation annealing at 300 °C reveals a densely covered array of parallel-aligned, elongated chain-like species of varying lengths—identified below as covalently linked oligomers (**Figure 2b, f**), in clear departure from the isolated monomers and irregular clusters observed without UV exposure (**Figure 1f**). Apparent-oligomer length statistics quantify this shift (**Figure 2c**): thermal annealing alone yields ~90% monomers and ~10% dimers with no longer chains, whereas UV-assisted treatment produces ~10 monomers, ~390 dimers, ~155 trimers, ~45 tetramers, ~10 pentamers, and ~3 hexamers per 50 × 50 $nm^2$ (bottom). Across more than 600 counted species, unreacted monomers account for less than 2%, while trimers through hexamers comprise roughly one-third.

Parallel-aligned chains are often displaced during scanning at mild tunneling currents (above ~10 pA, **Figure 2e**), resulting in disordered chain regions and bend chains. Sub-molecular inspection of an trimer reveals three box-shaped units aligned linearly end-to-end with a contracted center-to-center periodicity close to 1 nm. The measured STM length amounts to (35 ± 1 Å) compared to 41.3 Å in STM simulations, and thus the experimental lengths are too short to accommodate intact brominated precursors even in close contact (**Figure 2f, top**). Both this shortened repeat distance and the resulting linear configuration closely match the simulated image of a covalently linked trimer (**Figure 2f, bottom**), suggesting C–C coupling rather than C–Au–C or C–Br–C connectivity motifs.

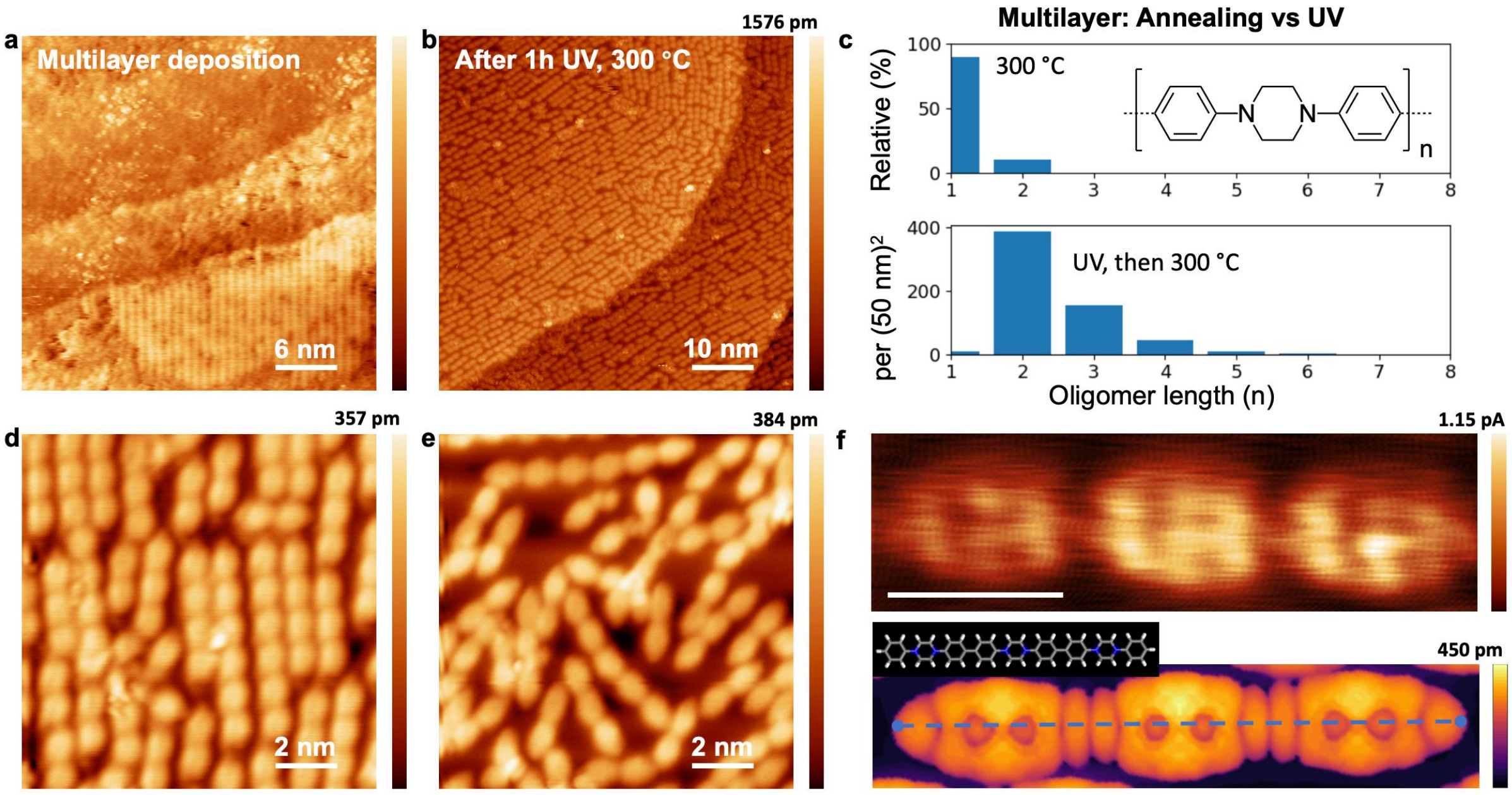

**Figure 2. Multilayer photodehalogenation, dehydrogenation and protopolymerisation.** (**a**) Large-scale STM data of multilayer BBPP on Au(111) after deposition at 90 °C for 3 min onto a 40 °C substrate. (**b**) STM data of BBPP chains after 60 min of UV irradiation and post-annealing of 300 °C for 30 min ($V_b = 0.9\,V, I_t = 10\,pA, T_{STM} = 5\,K$). (**c**) Statistical distributions of oligomer lengths after 300 °C annealing alone (top, relative percentage; inset shows the chemical structure of the BBPP oligomer) vs. 60 min UV irradiation followed by 300 °C annealing (bottom, counts per $(50\text{ nm})^2$ ). (**d**) STM data of a densely packed region with predominantly parallel-aligned oligomers (dimers, trimers, tetramers, and hexamers, $V_b = 0.9\,V, I_t = 10\,pA, T_{STM} = 5\,K$), and (**e**) sparser region with irregularly oriented oligomers (dimers, trimers, pentamers, and hexamers) and wide gaps exposing the Au(111) surface, which evolved after few minutes of measuring. ($V_b = 1.8\,V, I_t = 2\,pA, T_{STM} = 5\,K$). (**f**) Constant-height STM images of a trimer (upper) ($V_b = -2\,mV, T_{STM} = 5\,K$) scale bar: 1nm, length (35 ± 1) Å, and corresponding simulated STM image of a dehydrogenated and debrominated BBPP trimer (dashed blue line length: 41.3 Å) obtained via the same Tersoff-Hamann, DFT approach (lower) ($V_b = +0.4\,V, I_t = 10\,pA$).

## Discussion

The contrasting outcomes of purely thermal and UV-assisted treatments reflect a fundamental kinetic competition between dehydrogenation, molecular desorption and C–Br bond activation on Au(111)[3, 46, 47]. Under thermal annealing alone, the activation barrier for Ullmann coupling, as usually reported[46, 47], appears comparable to, or higher than, the dehydrogenation and desorption barrier for BBPP. Heating to 240–300 °C therefore both depletes and dehydrogenates before debromination can occur, leaving predominantly dehydrogenated monomers (**Figure 1d–f, Figure 2c**) and sporadic dimers (**Figure S1**). At such high temperatures, C–H scission side-reactions are likely to occur which explain cluster formation and open another competing pathway to debromination. UV irradiation bypasses this thermal bottleneck by providing a non-thermal photochemical pathway for C–Br activation at a low substrate temperature where desorption is negligible[41, 48, 49]. Subsequent heating at 300 °C serves primarily to desorb unreacted precursors and cleaved bromine[49, 50]. Equally central to this photoinduced route is the multilayer film architecture itself. First, it is worth noting that the multilayer deposition and 300°C alone leads to similar results as the data reported in **Figure 1**. Second, on bare Au(111), strong electronic hybridization between adsorbed aromatic precursors and the metal continuum typically induces ultrafast quenching of molecular excited states, suppressing photochemical dissociation in the first monolayer[21, 51]. Within a multilayer film, however, the lower BBPP layers can function as an ultrathin organic spacer that electronically decouples upper-layer molecules from the metallic substrate, prolonging excited-state lifetimes and enhancing photoreaction efficiency[32, 42, 52]. Alongside this metal-decoupling effect, the compact, anisotropic packing observed after irradiation (**Figure 2a**) likely imposes spatial confinement and favorable pre-alignment, which we term in-architecture synthesis, and raises the probability of consecutive end-to-end coupling over radical termination[53, 54] which may compete or complement purely diffusive radical-radical coupling.

Besides questions on the nature of radical-radical coupling in the multilayer regime, the mechanistic details of the light-induced debromination on metal-surfaces is a long-standing challenge (cf. Introduction). Multilayers add a layer of complexity to photo-induced mechanisms, since stacking simultaneously modifies both substrate–molecule decoupling and promotes a multitude of molecule-molecule interactions[4, 42, 50]. Linear-response time-dependent density functional theory (LR-TDDFT) in the gas phase (**Figure 3**) indicates that the characteristic energy provided by high pressure mercury lamp (253.7 nm  4.9 eV) can excite at least two dissociative channels (arrows). We note that the energy for photodissociation of C–Br in the gas phase molecule is larger for the non-dehydrogenated pristine BBPP than for the dehydrogenated form which features additional dissocitive channels (**Figure 3**, arrows). Therefore, gas-phase theory does not pose significant limitations in bromine photolysis following dehydrogenation of BBPP. Overall establishing the exact fraction of C–C bonds formed during UV exposure versus post-annealing is a serious challenge. A direct next step is to introduce a well-defined ultrathin insulating layer—such as BN[36, 55] or mica[32]—to benchmark photo-driven polymerization directly in the monolayer regime[56-59].

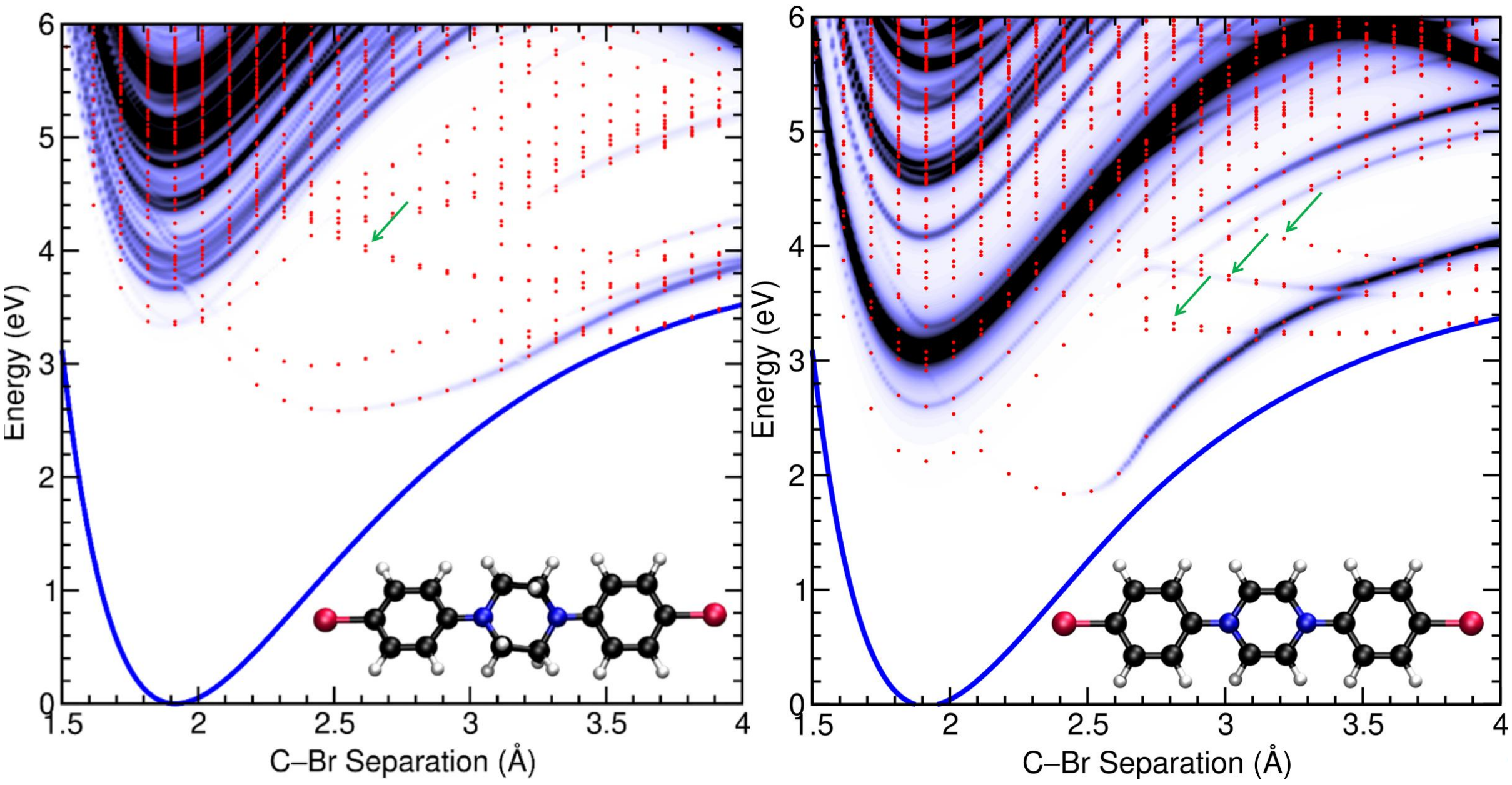

**Figure 3. Time-dependent density functional theory gas-phase debromination of BBPP vs dehydrogenated BBPP.** Potential energy profile and linear-response time-dependent density functional theory (LR-TDDFT) excitation spectra of gas-phase BBPP along the C–Br bond dissociation coordinate. The solid blue curve represents the ground-state potential energy curve relative to the equilibrium geometry (0 eV at a C–Br separation of ~ *1.9* Å). Red dots denote discrete vertical excitation energies added to the ground-state energy calculated at each sampled C–Br separation (every 0.1 Å from the equilibrium point). The light-to-dark shaded map shows the corresponding broadened LR-TDDFT optical absorption spectra, where darker shading indicates higher cumulative optical absorption intensity. The inset displays the optimized ground-state molecular structure of BBPP.

## Conclusion

We have demonstrated that combining UV irradiation, multilayer deposition and post-annealing overcomes the debromination bottleneck of purely thermal activation for BBPP on Au(111), generating covalently linked oligomers up to hexamers where thermal treatment alone leaves predominantly unreacted monomers and sporadic dimers. High-resolution STM imaging and Tersoff–Hamann simulations verify both the intact monomer assemblies under thermal annealing and the linear backbone of covalently coupled chains. Together, these findings establish BBPP/Au(111) as a model system for light-driven on-surface synthesis and motivate benchmark comparisons on ultrathin insulating layers, such as BN and mica, to optimise chain length and further study the effect of metal-decoupling in photoinduced on-surface synthesis.

# Methods

## Sample preparation

Au(111) single crystals were cleaned under ultra-high vacuum (UHV) by repeated cycles of $Ar^{+}$ sputtering (10 keV, $1 \times 10^{-5}$ mbar, 5 min) and annealing at 300 ℃ for 5 min (three cycles) until atomically flat terraces with herringbone were confirmed by STM.

## Molecular synthesis

1,4-bis(4-bromophenyl)piperazine was synthesized following a procedure reported in the literature[60]. See more synthesis details in **Section S1, Supporting Information**.

## Molecular deposition

1,4-bis(4-bromophenyl)piperazine (BBPP) multilayers were thermally deposited from a glass crucible/Knudsen cell under UHV ($10^{-8}$ mbar) held at 70-90 °C for 3 minutes.

## UV irradiation

UV irradiated the sample from a Ultraviolet-enhanced fused quartz glass view port, generated by a high pressure Hg vapor lamp source from FOCUS GmbH.

## STM characterization

STM measurements were carried out in UHV at 4.5 K equipped with a Pt/Ir tip. Large-scale and monomer-resolution images were acquired in constant-current mode, while sub-molecular oligomer imaging was performed in constant-height mode. Image processing, flattening, and statistical oligomer-length analysis were performed using Gwyddion[61].

## STM simulations

All structures were pre-relaxed with the machine-learned interatomic potential UMA (uma-s-1p2p1, OC25 task)[62] using the FIRE algorithm with fixed Au atoms until the maximum force was below 0.05 eV/Å. Kohn–Sham states were then computed with GPAW 25.1.0[63] using the PAW method, a plane-wave basis (340 eV cutoff), LDA, a $4 \times 4 \times 1$ k-point mesh and 4 Å of vacuum on each side of the slab. STM images were simulated in the Tersoff–Hamann approximation[64] from the local density of states computed with ASE[65]. For a spin-paired calculation we multiplied the LDOS by 2 so that it matches the electron charge density $n(r)$ in the bias window. We related $n$ to the tunnelling current with the empirical relation of Hofer et al.[66], $n\ [\text{e Å}^{-3}] \approx 2 \times 10^{-4}\ \sqrt{(I\ [\text{nA}])}$, and used it in both directions. For constant-current images, we converted each set-point current to a density isovalue and took the height of that isosurface at every lateral grid point. For constant-height images, we linearly interpolated $n$ between real-space grid planes at the chosen tip height above the topmost atom and converted it to a current. Both imaging modes therefore use the same current scale in pA. All structures were imaged with identical parameters.

## Linear response time-dependent density functional theory (LR-TDDFT)

DFT was performed using the grid-based projector-augmented wave (GPAW) method, employing the generalized gradient approximation (GGA) of Perdew, Burke, and Ernzerhofer (PBE) for the exchange and correlation (xc) functional. The Kohn- Sham (KS) wave functions have been represented on a real-space (RS) grid using a $h = 0.2$ Å grid spacing. All structures have been relaxed to obtain a maximum force below 0.03 eV/Å, employing an electronic broadening of $k B T = 25$ meV extrapolated to $ST \rightarrow 0$, with the C—Br bond length fixed and both stretched and compressed to model C-Br dissociation using the atomic simulation environment (ASE). The optical absorption spectra for each structure have been obtained using linear-response time-dependent density functional theory (LR-TDDFT).

## Acknowledgments

We gratefully acknowledge Ian for the initial synthesis of the material, Jihwan Park for contributing to the introduction and Alejandro Perez-Paz for preliminary calculations. The authors verified all content and assume full responsibility for the final work. This work was partly funded by The National Natural Science Foundation of China (NSFC), Research Fund for International Excellent Young Scientists (RFIS-II), the Chinese Academy of Sciences (Grants nos. QYZDBSSW-SLH038, no. 11974403, 12504279 and 12304238, 12474178, W2532008, XDB33000000 and XDB33030300), the Deutsche Forschungsgemeinschaft (DFG, German Research Foundation) Cluster of Excellence ‘Matters of Activity. Image Space Material’ (no. 390648296). G.M. acknowledges support from the IOP-Humboldt postdoctoral fellowship in physics.

**Author contributions:** J.L. drafted the first version of the manuscript with support from Y.W. and C.-A.P. and employed Gemini Neon (Google web interface, 2026) for suggestions and critcism on the discussion. G.M., Y.J. and C.-A.P. performed the STM measurements, and J.D.C.-G. performed the STM simulations. D.M. performed the TDDFT calculations. I.S.M., J.T., X.X. and A.N. contributed to the synthetic methods. A.N. and C.-A.P. designed the research. All authors discussed the research.

# References

1. Palma, C. A.; Samorì, P., Blueprinting macromolecular electronics. *Nature Chemistry* **2011**.
2. Méndez, J.; López, M. F.; Martín-Gago, J. Á., On-surface synthesis of cyclic organic molecules. *Chemical Society reviews* **2011**.
3. Clair, S.; de Oteyza, D. G., Controlling a Chemical Coupling Reaction on a Surface: Tools and Strategies for On-Surface Synthesis. *Chemical Reviews* **2019,** *119* (7), 4717-4776.
4. Grill, L.; Hecht, S., Covalent on-surface polymerization. *Nature Chemistry* **2020,** *12* (2), 115-130.
5. Bieri, M.; Treier, M.; Cai, J.; Aït-Mansour, K.; Ruffieux, P.; Gröning, O.; Gröning, P.; Kastler, M.; Rieger, R.; Feng, X.; Müllen, K.; Fasel, R., Porous graphenes: two-dimensional polymer synthesis with atomic precision. *Chemical Communications* **2009,** (45).
6. Björk, J., Reaction mechanisms for on-surface synthesis of covalent nanostructures. *Journal of Physics: Condensed Matter* **2016,** *28* (8), 083002.
7. Grill, L.; Dyer, M.; Lafferentz, L.; Persson, M.; Peters, M. V.; Hecht, S., Nano-architectures by covalent assembly of molecular building blocks. *Nature Nanotechnology* **2007,** *2* (11), 687-691.
8. Cai, Z. F.; Chen, T.; Wang, D., Insights into the Polymerization Reactions on Solid Surfaces Provided by Scanning Tunneling Microscopy. *Journal of Physical Chemistry Letters* **2023,** *14* (10), 2463-2472.
9. Cai, J.; Ruffieux, P.; Jaafar, R.; Bieri, M.; Braun, T.; Blankenburg, S.; Muoth, M.; Seitsonen, A. P.; Saleh, M.; Feng, X.; Müllen, K.; Fasel, R., Atomically precise bottom-up fabrication of graphene nanoribbons. *Nature* **2010,** *466* (7305), 470-473.
10. Talirz, L.; Söde, H.; Dumslaff, T.; Wang, S.; Sanchez-Valencia, J. R.; Liu, J.; Shinde, P.; Pignedoli, C. A.; Liang, L.; Meunier, V.; Plumb, N. C.; Shi, M.; Feng, X.; Narita, A.; Müllen, K.; Fasel, R.; Ruffieux, P., On-Surface Synthesis and Characterization of 9-Atom Wide Armchair Graphene Nanoribbons. *ACS Nano* **2017,** *11* (2), 1380-1388.
11. Ruffieux, P.; Wang, S.; Yang, B.; Sánchez-Sánchez, C.; Liu, J.; Dienel, T.; Talirz, L.; Shinde, P.; Pignedoli, C. A.; Passerone, D.; Dumslaff, T.; Feng, X.; Müllen, K.; Fasel, R., On-surface synthesis of graphene nanoribbons with zigzag edge topology. *Nature* **2016,** *531* (7595), 489-492.
12. Basagni, A.; Sedona, F.; Pignedoli, C. A.; Cattelan, M.; Nicolas, L.; Casarin, M.; Sambi, M., Molecules–Oligomers–Nanowires–Graphene Nanoribbons: A Bottom-Up Stepwise On-Surface Covalent Synthesis Preserving Long-Range Order. *Journal of the American Chemical Society* **2015,** *137* (5), 1802-1808.
13. Treier, M.; Pignedoli, C. A.; Laino, T.; Rieger, R.; Müllen, K.; Passerone, D.; Fasel, R., Surface-assisted cyclodehydrogenation provides a synthetic route towards easily processable and chemically tailored nanographenes. *Nature Chemistry* **2011,** *3* (1), 61-67.
14. Chen, M.; Xiao, J.; Steinrück, H.-P.; Wang, S.; Wang, W.; Lin, N.; Hieringer, W.; Gottfried, J. M., Combined Photoemission and Scanning Tunneling Microscopy Study of the Surface-Assisted Ullmann Coupling Reaction. *The Journal of Physical Chemistry C* **2014,** *118* (13), 6820-6830.
15. Bronner, C.; Björk, J.; Tegeder, P., Tracking and Removing Br during the On-Surface Synthesis of a Graphene Nanoribbon. *The Journal of Physical Chemistry C* **2015,** *119* (1), 486-493.
16. Talirz, L.; Ruffieux, P.; Fasel, R., On-Surface Synthesis of Atomically Precise Graphene Nanoribbons. *Advanced Materials* **2016,** *28* (29), 6222-6231.
17. Bronner, C.; Stremlau, S.; Gille, M.; Brauße, F.; Haase, A.; Hecht, S.; Tegeder, P., Aligning the Band Gap of Graphene Nanoribbons by Monomer Doping. *Angewandte Chemie International Edition* **2013,** *52* (16), 4422-4425.
18. H. Vo, T.; Shekhirev, M.; A. Kunkel, D.; Orange, F.; J.-F. Guinel, M.; Enders, A.; Sinitskii, A., Bottom-up solution synthesis of narrow nitrogen-doped graphene nanoribbons. *Chemical Communications* **2014,** *50* (32), 4172-4174.

19. Wang, X.; Richter, M.; He, Y.; Björk, J.; Riss, A.; Raju, R. R.; Garnica, M.; Hennersdorf, F.; Weigand, J. J.; Narita, A.; Berger, R.; Feng, X.; Auwärter, W.; Barth, J. V.; Palma, C. A.; Müllen, K., Exploration of pyrazine-embedded antiaromatic polycyclic hydrocarbons generated by solution and on-surface azomethine ylide homocoupling. *Nature Communications* **2017**.

20. Zhao, X.; Liu, L.; Zhang, Z.; Qin, T.; Hu, J.; Ying, L.; Zhu, J.; Wang, T.; Miao, X., On-surface synthesis of organometallic nanorings linked by unconventional intermediates of the Ullmann reaction. *Chemical Science* **2025,** *16* (21), 9348-9356.

21. Zhou, X. L.; Zhu, X. Y.; White, J. M., Photochemistry at Adsorbate Metal Interfaces. *Surf. Sci. Rep.* **1991,** *13* (3-6), 73-220.

22. Kamat, P. V., Photochemistry on nonreactive and reactive (semiconductor) surfaces. *Chem. Rev.* **1993,** *93* (1), 267-300.

23. Ho, W., Surface Photochemistry. *Surf. Sci.* **1994,** *299* (1-3), 996-1007.

24. Zhu, X. Y., Surface Photochemistry. *Ann. Rev. Phys. Chem.* **1994,** *45*, 113-144.

25. Palmino, F.; Loppacher, C.; Chérioux, F., Photochemistry Highlights on On-Surface Synthesis. *ChemPhysChem* **2019,** *20* (18), 2271-2280.

26. Lackinger, M., On-surface synthesis – there will be light. *Trends in Chemistry* **2022,** *4* (6), 471-474.

27. Frezza, F.; Jelínek, P.; Canola, S.; Sánchez-Grande, A., Light-Induced On-Surface Reactions: Bridging Photochemistry and Surface Science. *ChemPlusChem* **2025,** *90* (11).

28. Wang, Y.; Grabicki, N.; Orio, H.; Cojal González, J. D.; Li, J.; Gao, J.; Zhang, X.; Cerqueira, T. F. T.; Marques, M. A. L.; Jiang, Z.; Reinert, F.; Dumele, O.; Palma, C.-A., In-Architecture X-ray Assisted C–Br Dissociation for On-Surface Fabrication of Nanodiamond Chains. *ACS Applied Nano Materials* **2025,** *8* (38), 18469-18478.

29. Miao, G. Y.; Jin, Y.; Cojal González, J. D.; Wang, Y.; Narita, A.; Palma, C. A., Photopolymerization advantage in hybrid sp2/sp3-carbon piperidine chains. *in prep.* **2026**.

30. Wang, Y.; Mowbray, D. J.; Cojal-González, J. D.; Long, J.; Douglas, C.; Dumele, O.; Palma, C.-A., X-ray assisted in-architecture dehalogenation: Non-resonant photoelectron emission reaction mechanisms. Topics in Catalysis, in review.

31. Wang, Y.; Mowbray, D.; Dumele, O.; Narita, A.; Palma, C.-A., Photochemistry and Photophysics at Interfaces for On-Surface Synthesis. in press.

32. Palma, C.-A.; Diller, K.; Berger, R.; Welle, A.; Björk, J.; Cabellos, J. L.; Mowbray, D. J.; Papageorgiou, A. C.; Ivleva, N. P.; Matich, S.; Margapoti, E.; Niessner, R.; Menges, B.; Reichert, J.; Feng, X.; Räder, H. J.; Klappenberger, F.; Rubio, A.; Müllen, K.; Barth, J. V., Photoinduced C–C Reactions on Insulators toward Photolithography of Graphene Nanoarchitectures. *Journal of the American Chemical Society* **2014,** *136* (12), 4651-4658.

33. Basagni, A.; Colazzo, L.; Sedona, F.; Marino, M. D.; Carofiglio, T.; Lubian, E.; Forrer, D.; Vittadini, A.; Casarin, M.; Verdini, A.; Cossaro, A.; Floreano, L.; Sambi, M., Stereoselective photopolymerization of tetraphenylporphyrin derivatives on Ag(110) at the sub-monolayer level. *Chemistry - A European Journal* **2014,** *20* (44), 14296-14304.

34. Basagni, A.; Ferrighi, L.; Cattelan, M.; Nicolas, L.; Handrup, K.; Vaghi, L.; Papagni, A.; Sedona, F.; Di Valentin, C.; Agnoli, S.; Sambi, M., On-surface photo-dissociation of C-Br bonds: Towards room temperature Ullmann coupling. *Chemical Communications* **2015,** *51* (63), 12593-12596.

35. Palma, C. A., Photon and Electron Induced Macromolecular Synthesis on Insulating Surfaces. In *Photon and Electron Induced Macromolecular Synthesis on Insulating Surfaces, Encyclopedia of Interfacial Chemistry*, Wandelt, K., Ed. Elsevier: Oxford, 2018; pp 361-369.

36. Zhang, X.; Gärisch, F.; Chen, Z.; Hu, Y.; Wang, Z.; Wang, Y.; Xie, L.; Chen, J.; Li, J.; Barth, J. V.; Narita, A.; List-Kratochvil, E.; Müllen, K.; Palma, C.-A., Self-assembly and photoinduced fabrication of conductive nanographene wires on boron nitride. *Nature Communications* **2022,** *13* (1), 442.

37. Schunke, C.; Schweer, P.; Engelage, E.; Austin, D.; Switzer, E. D.; Rahman, T. S.; Morgenstern, K., Increased Selectivity in Photolytic Activation of Nanoassemblies Compared to Thermal Activation in On-Surface Ullmann Coupling. *ACS Nano* **2024,** *18* (18), 11665-11674.

38. Jiang, H.; Zhu, Z.; Zhang, X.; Yuan, S.; Guo, K.; Li, J.; Sun, Q., Exploring Selective Photochemistry on Metal Surfaces through Wavelength-Dependent Light Excitation. *Nano Letters* **2025,** *25* (24), 9597-9604.

39. Fu, Y.; Han, Y.; Gong, J.; Li, J.; Wang, Y.; Yan, C.; Wan, R.; Zhang, X.; Gao, J. Light-Driven On-Surface Synthesis: Mechanisms, Strategies, and Architectures *Nanomaterials* [Online], 2026, p. 534.

40. Nacci, C.; Schied, M.; Civita, D.; Magnano, E.; Nappini, S.; Píš, I.; Grill, L., Thermal- vs Light-Induced On-Surface Polymerization. *The Journal of Physical Chemistry C* **2021,** *125* (41), 22554-22561.

41. Para, F.; Bocquet, F.; Nony, L.; Loppacher, C.; Féron, M.; Cherioux, F.; Gao, D. Z.; Federici Canova, F.; Watkins, M. B., Micrometre-long covalent organic fibres by photoinitiated chain-growth radical polymerization on an alkali-halide surface. *Nature Chemistry* **2018,** *10* (11), 1112-1117.

42. Grossmann, L.; King, B. T.; Reichlmaier, S.; Hartmann, N.; Rosen, J.; Heckl, W. M.; Björk, J.; Lackinger, M., On-surface photopolymerization of two-dimensional polymers ordered on the mesoscale. *Nature Chemistry* **2021,** *13* (8), 730-736.

43. Shen, Q.; He, J. H.; Zhang, J. L.; Wu, K.; Xu, G. Q.; Wee, A. T. S.; Chen, W., Self-assembled two-dimensional nanoporous molecular arrays and photoinduced polymerization of 4-bromo-4′-hydroxybiphenyl on Ag(111). *The Journal of Chemical Physics* **2015,** *142* (10).

44. Buntin, S. A.; Richter, L. J.; Cavanagh, R. R.; King, D. S., Optically Driven Surface Reactions: Evidence for the Role of Hot Electrons. *Physical Review Letters* **1988,** *61* (11), 1321-1324.

45. Guo, H.; Saalfrank, P.; Seideman, T., Theory of photoinduced surface reactions of admolecules. *Prog. Surf. Sci.* **1999,** *62* (7-8), 239-303.

46. Lackinger, M., Surface-assisted Ullmann coupling. *Chemical Communications* **2017,** *53* (56), 7872-7885.

47. Björk, J.; Hanke, F.; Stafström, S., Mechanisms of Halogen-Based Covalent Self-Assembly on Metal Surfaces. *Journal of the American Chemical Society* **2013,** *135* (15), 5768-5775.

48. Jiang, H.; He, Y.; Lu, J.; Zheng, F.; Zhu, Z.; Yan, Y.; Sun, Q., Unraveling the Mechanisms of On-Surface Photoinduced Reaction with Polarized Light Excitations. *ACS Nano* **2024,** *18* (1), 1118-1125.

49. Fritton, M.; Duncan, D. A.; Deimel, P. S.; Rastgoo-Lahrood, A.; Allegretti, F.; Barth, J. V.; Heckl, W. M.; Björk, J.; Lackinger, M., The Role of Kinetics versus Thermodynamics in Surface-Assisted Ullmann Coupling on Gold and Silver Surfaces. *Journal of the American Chemical Society* **2019,** *141* (12), 4824-4832.

50. Eichhorn, J.; Nieckarz, D.; Ochs, O.; Samanta, D.; Schmittel, M.; Szabelski, P. J.; Lackinger, M., On-Surface Ullmann Coupling: The Influence of Kinetic Reaction Parameters on the Morphology and Quality of Covalent Networks. *ACS Nano* **2014,** *8* (8), 7880-7889.

51. Lindstrom, C. D.; Zhu, X. Y., Photoinduced Electron Transfer at Molecule-Metal Interfaces. *Chemical Reviews* **2006,** *106* (10), 4281-4300.

52. Comstock, M. J.; Levy, N.; Kirakosian, A.; Cho, J.; Lauterwasser, F.; Harvey, J. H.; Strubbe, D. A.; Fréchet, J. M. J.; Trauner, D.; Louie, S. G.; Crommie, M. F., Reversible Photomechanical Switching of Individual Engineered Molecules at a Metallic Surface. *Physical Review Letters* **2007,** *99* (3), 038301.

53. Lafferentz, L.; Eberhardt, V.; Dri, C.; Africh, C.; Comelli, G.; Esch, F.; Hecht, S.; Grill, L., Controlling on-surface polymerization by hierarchical and substrate-directed growth. *Nature Chemistry* **2012,** *4* (3), 215-220.

54. Okawa, Y.; Aono, M., Nanoscale control of chain polymerization. *Nature* **2001,** *409* (6821), 683-684.

55. Riss, A.; Richter, M.; Paz, A. P.; Wang, X.; Raju, R. R.; He, Y.; Ducke, J.; Corral, E.; Wuttke, M.; Seufert, K.; Garnica, M.; Rubio, A.; Barth, J. V.; Narita, A.; Müllen, K.; Berger, R.; Feng, X.; Palma, C. A.; Auwärter, W., Polycyclic aromatic chains on metals and insulating layers by repetitive [3+2] cycloadditions. *Nature Communications* **2020**.

56. Repp, J.; Meyer, G.; Stojković, S. M.; Gourdon, A.; Joachim, C., Molecules on Insulating Films: Scanning-Tunneling Microscopy Imaging of Individual Molecular Orbitals. *Physical Review Letters* **2005,** *94*, 026803.

57. Kaiser, K.; Scriven, L. M.; Schulz, F.; Gawel, P.; Gross, L.; Anderson, H. L., An sp-hybridized molecular carbon allotrope, cyclo[18]carbon. *Science* **2019,** *365* (6459), 1299-1301.

58. Pavliček, N.; Gross, L., Generation, manipulation and characterization of molecules by atomic force microscopy. *Nature Reviews Chemistry* **2017,** *1*, 0005.

59. Doppagne, B.; Chong, M. C.; Bulou, H.; Boeglin, A.; Scheurer, F.; Schull, G., Electrofluorochromism at the single-molecule level. *Science* **2018,** *361* (6399), 251-255.

60. Peng, T.; Peng, H.-Q., Piperazine: a promising building block for aggregation-induced emission materials. *Journal of Materials Chemistry C* **2023,** *11* (38), 12894-12899.

61. Nečas, D.; Klapetek, P., Gwyddion: An open-source software for SPM data analysis. *Central European Journal of Physics* **2011,** *10*.

62. Wood, B. M.; Dzamba, M.; Fu, X.; Gao, M.; Shuaibi, M.; Barroso-Luque, L.; Abdelmaqsoud, K.; Gharakhanyan, V.; Kitchin, J. R.; Levine, D. S.; Michel, K.; Sriram, A.; Cohen, T.; Das, A.; Rizvi, A.; Sahoo, S. J.; Ulissi, Z. W.; Zitnick, C. L. In *UMA: A Family of Universal Models for Atoms*, Advances in Neural Information Processing Systems (NeurIPS 2025), 2025; pp 143528-143564.

63. Mortensen, J. J.; Larsen, A. H.; Kuisma, M.; Ivanov, A. V.; Taghizadeh, A.; Peterson, A.; Haldar, A.; Dohn, A. O.; Schäfer, C.; Jónsson, E. Ö.; Hermes, E. D.; Nilsson, F. A.; Kastlunger, G.; Levi, G.; Jónsson, H.; Häkkinen, H.; Fojt, J.; Kangsabanik, J.; Sødequist, J.; Lehtomäki, J.; Heske, J.; Enkovaara, J.; Winther, K. T.; Dulak, M.; Melander, M. M.; Ovesen, M.; Louhivuori, M.; Walter, M.; Gjerding, M.; Lopez-Acevedo, O.; Erhart, P.; Warmbier, R.; Würdemann, R.; Kaappa, S.; Latini, S.; Boland, T. M.; Bligaard, T.; Skovhus, T.; Susi, T.; Maxson, T.; Rossi, T.; Chen, X.; Schmerwitz, Y. L. A.; Schiøtz, J.; Olsen, T.; Jacobsen, K. W.; Thygesen, K. S., GPAW: An open Python package for electronic structure calculations. *The Journal of Chemical Physics* **2024,** *160* (9), 092503.

64. Tersoff, J.; Hamann, D. R., Theory of the scanning tunneling microscope. *Physical Review B* **1985,** *31* (2), 805-813.

65. Larsen, A. H.; Mortensen, J. J.; Blomqvist, J.; Castelli, I. E.; Christensen, R.; Dułak, M.; Friis, J.; Groves, M. N.; Hammer, B.; Hargus, C.; Hermes, E. D.; Jennings, P. C.; Jensen, P. B.; Kermode, J.; Kitchin, J. R.; Kolsbjerg, E. L.; Kubal, J.; Kaasbjerg, K.; Lysgaard, S.; Maronsson, J. B.; Maxson, T.; Olsen, T.; Pastewka, L.; Peterson, A.; Rostgaard, C.; Schiøtz, J.; Schütt, O.; Strange, M.; Thygesen, K. S.; Vegge, T.; Vilhelmsen, L.; Walter, M.; Zeng, Z.; Jacobsen, K. W., The atomic simulation environment—a Python library for working with atoms. *Journal of Physics: Condensed Matter* **2017,** *29* (27), 273002.

66. Hofer, W. A.; Foster, A. S.; Shluger, A. L., Theories of scanning probe microscopes at the atomic scale. *Reviews of Modern Physics* **2003,** *75* (4), 1287-1331.

# Supporting Information for

## Multilayer-enabled on-surface photopolymerization of diaza-polyphenylene

Jun Long[1,2], Guangyao Miao[1,3], Yan Wang[1,3], Yichen Jin[3], Jingyun Tan[4], José D. Cojal-Gonzalez[3], Alejandro Perez-Paz[5], Islam S. Marae[4], Duncan Mowbray[6], Xiushang Xu[7], Akimitsu Narita[4], C.-A. Palma[1,2]

[1]Chinese Academy of Sciences, Institute of Physics, 100190 Beijing, P. R. China
[2]University of Chinese Academy of Sciences, 100190 Beijing, P. R. China
[3]Humboldt-Universität zu Berlin, Department of Physics, 12489 Berlin, Germany
[4]Organic and Carbon Nanomaterials Unit, Okinawa Institute of Science and Technology Graduate University, Okinawa, Japan
[5]Departamento de Química, National University of Colombia, 111321 Bogotá, Colombia
[6]Nanostructured Materials Engineering Group, School of Physical Sciences and Nanotechnology, Yachay Tech University, Urcuquí 100119, Ecuador
[7]Marine College, Shandong University, 264209 Weihai, P. R. China

### Section S1. Synthesis methods

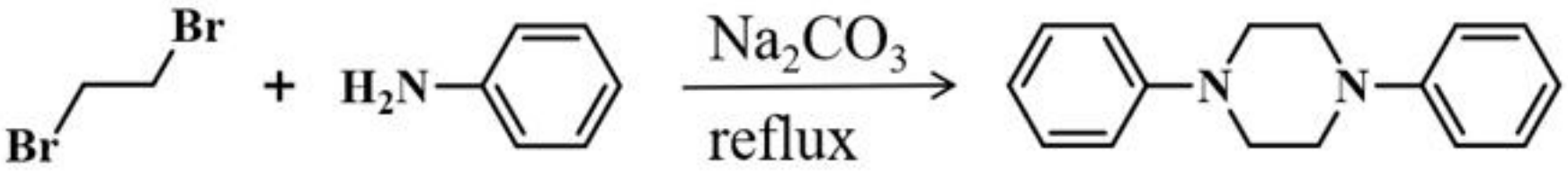

**Scheme S1**. Thesynthesis of PA-H[1].

**Synthesis of PA-H**: Dibromoethane (2 mL, 23.10 mmol), aniline (2 mL, 21.94mmol) and Na2CO3 (3 g, 28.30 mmol) was added into a round bottom flask. The mixture was reflux for 6 h and was then cooled to room temperature. The organic layer was separated by extracting several times with dichloromethane (DCM). The organic phase was dried over anhydrous Na2SO4 and the solvent was evaporated under reduced pressure. Recrystallization from DCM/MeOH twice resulted in a white powder (1.12 g, yield = 43 %). The single crystal of PA-H was obtained in a tube by slowly evaporating in DCM at room temperature (colorless, square).

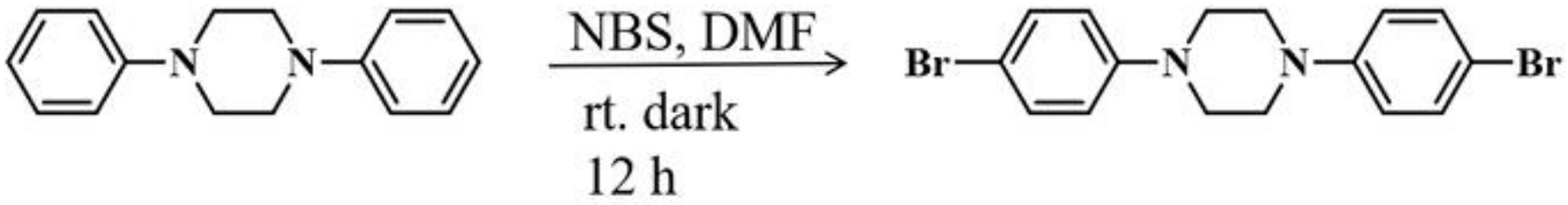

**Scheme S2**.The synthesis of PPBB[1].

**Synthesis of PPBB**: PA-H (1.02 g, 4.29 mmol) was added into a double port bottles containing DMF (10 mL) under condition of ice water bath. N-bromosuccinimide (NBS) (1.66 g, 9.33 mmol) was then dissolved in DMF (18 mL), which was slowly pipetted into the double port bottle. The mixture was stirred 12 h in dark at room temperature. Water was infused into the mixture and white deposit appeared. Then, it was purified by DCM:PE (1:2, v/v) on silica gel column to afford the pure PPBB as white solid (1.02 g, yield = 60 %).

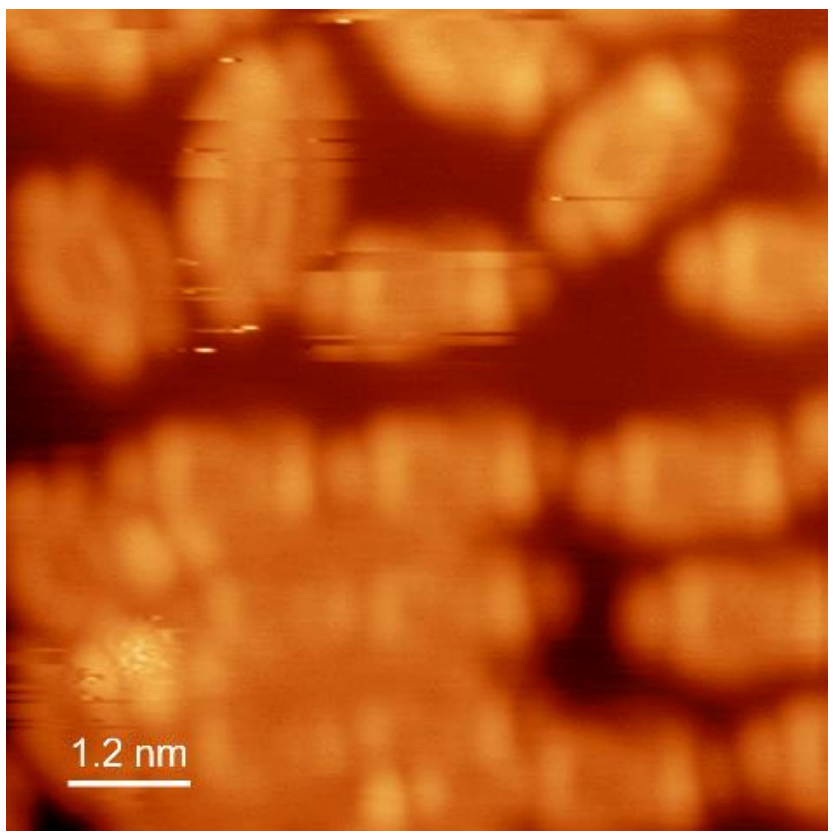

**Fig. S1** STM data showing two thermally debrominated BBPP dimers.

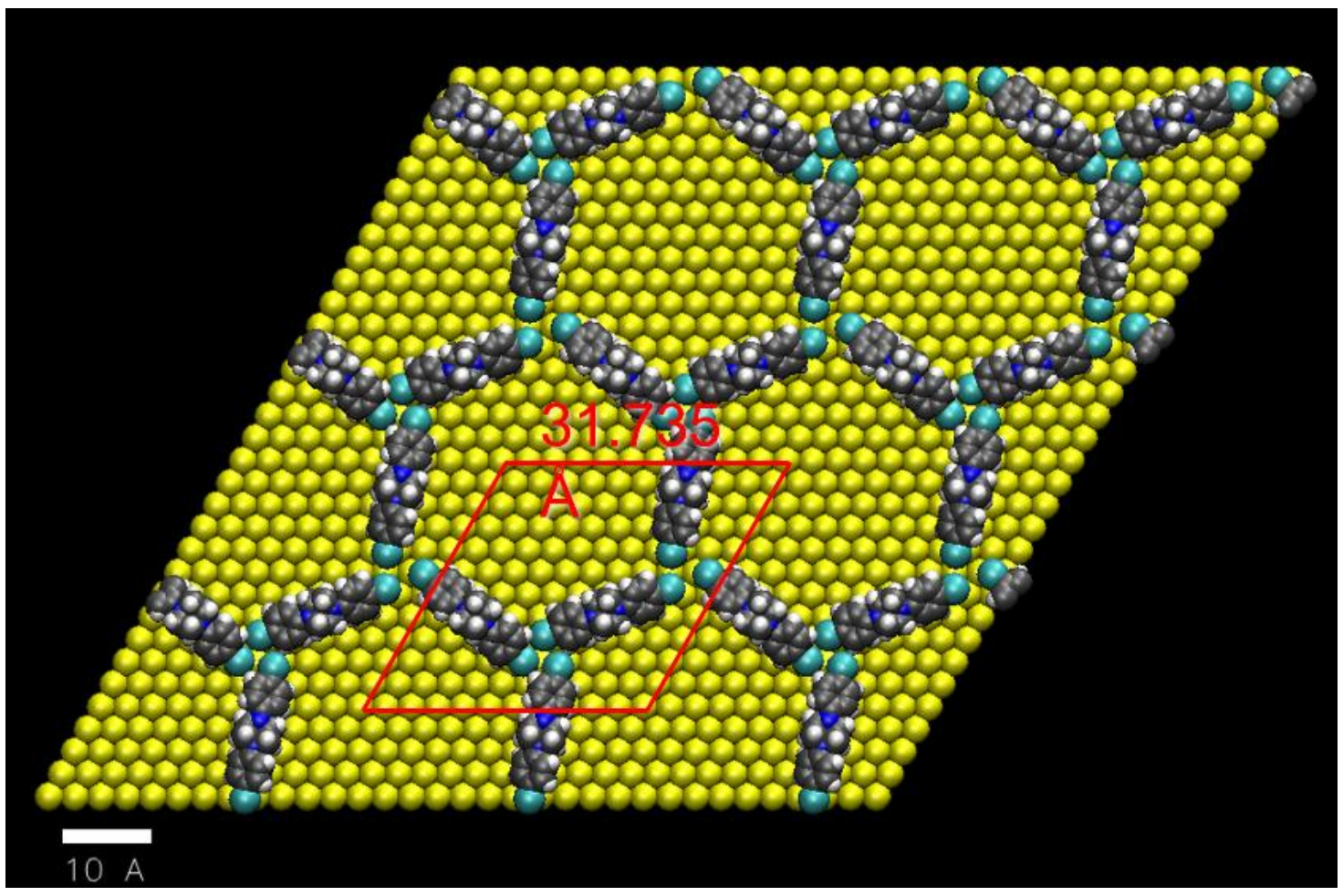

**Fig. S2.** Adsorption configuration for simulated STM image of intact BBPP hexagonal network.

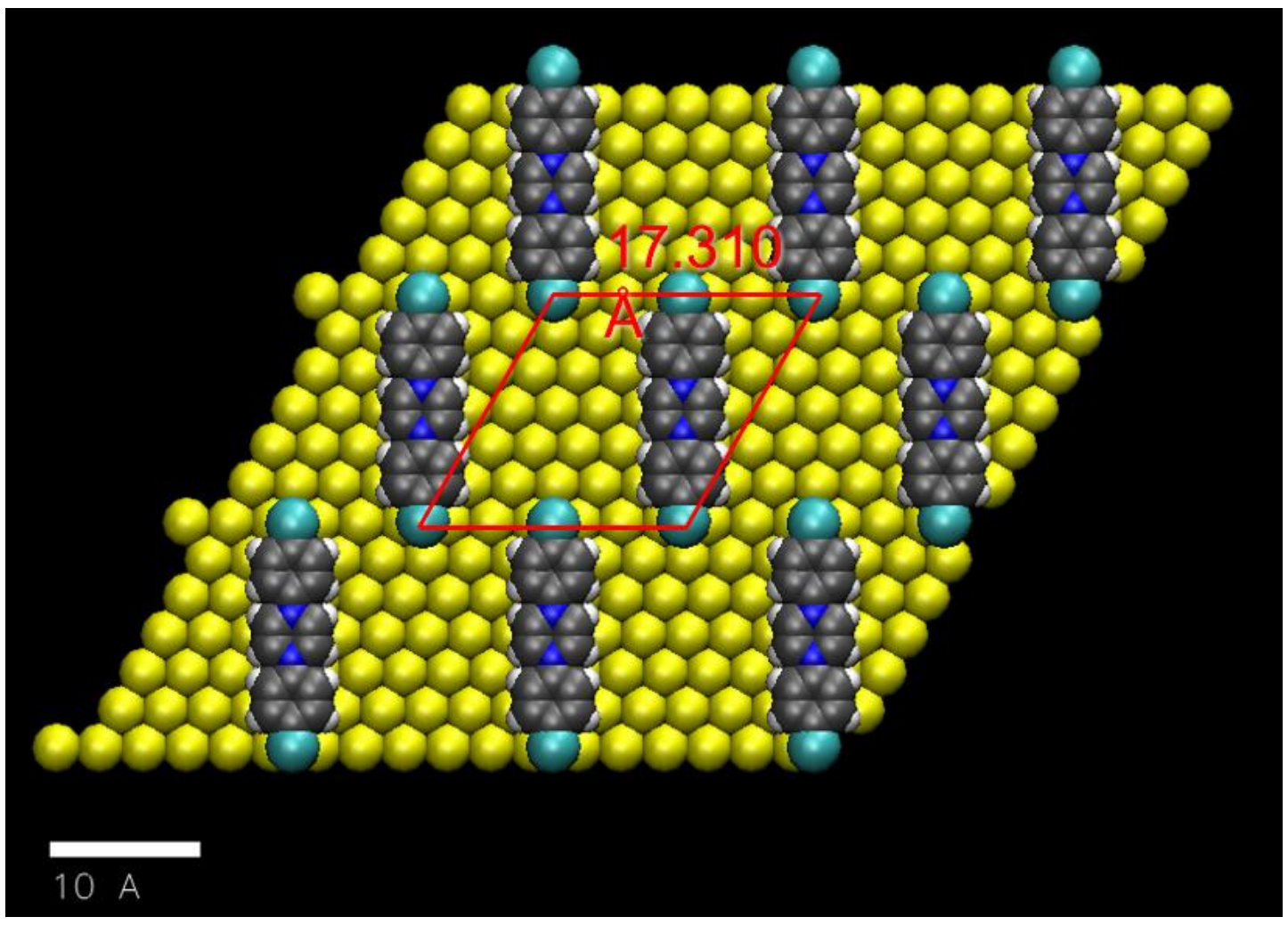

**Fig. S3** Adsorption configuration for simulated STM image of dehydro BBPP monomer.

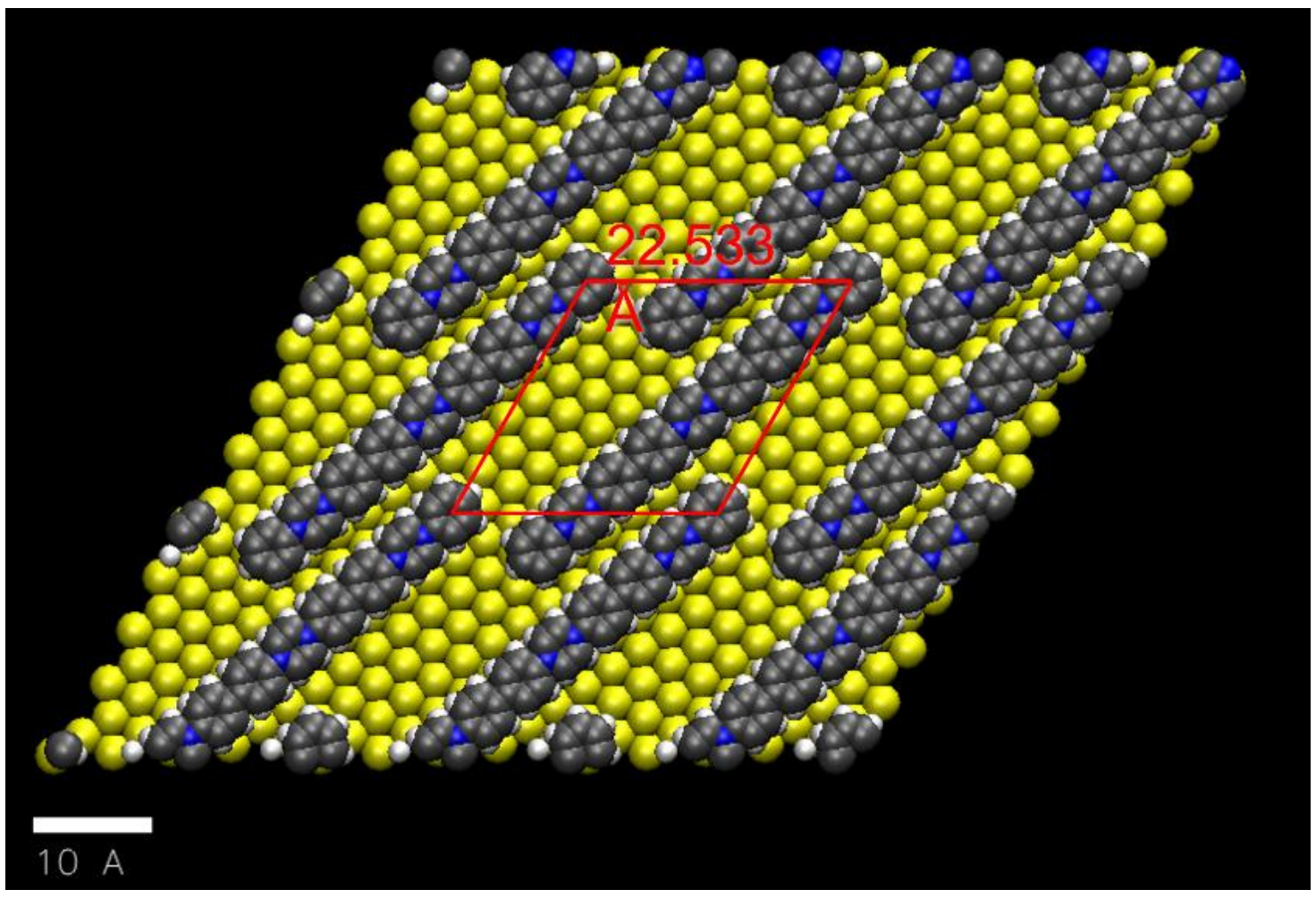

**Fig. S4** Adsorption configuration for simulated STM image of dehydro and debrominated trimer.

## References

1. Peng, T.; Peng, H.-Q., Piperazine: a promising building block for aggregation-induced emission materials. *Journal of Materials Chemistry C* **2023,** *11* (38), 12894-12899.
2. Kang, D. H.; Koga, M.; Haldar, N.; Neumark, D. M., Dynamics of photoexcited 5-bromouracil and 5-bromo-2′-deoxyuridine studied by extreme ultraviolet time-resolved photoelectron spectroscopy in liquid flat jets. *Chemical Science* **2024,** *15* (41), 17245-17255.
3. Kozlowski, P. M.; Liu, H.; Kornobis, K.; Lodowski, P.; Jaworska, M., TD-DFT insight into photodissociation of the Co-C bond in coenzyme B12. **2014,** *Volume 1 - 2013*.